\documentclass[aps,prd,preprint,longbibliography,nofootinbib,amsmath,amssymb]{revtex4-1}
\usepackage[T1]{fontenc}
\usepackage{bm}
\usepackage{graphicx}
\usepackage{tikz}
\usetikzlibrary{decorations.pathmorphing}
\usepackage[colorlinks=true,linkcolor=blue,citecolor=blue,urlcolor=blue]{hyperref}
\newcommand{\dd}{\mathrm{d}}
\newcommand{\IR}{\mathrm{IR}}
\newcommand{\UV}{\mathrm{UV}}
\newcommand{\FT}{\mathrm{FT}}
\newcommand{\cons}{\mathrm{cons}}
\newcommand{\diss}{\mathrm{diss}}
\newcommand{\tot}{\mathrm{tot}}
\newcommand{\ii}{\mathcal I}
\newcommand{\Om}{\bm{\Omega}}
\newcommand{\rN}{\bm r_{\rm N}}
\newcommand{\aN}{\bm a_{\rm N}}
\newcommand{\LN}{\bm L_{\rm N}}
\newcommand{\vinf}{v_\infty}

\begin{document}
\title{Effect of local dissipative tails on asymptotic observables}
\author{Stefano Foffa}
\email{stefano.foffa@unige.ch}
\affiliation{D\'epartement de Physique Th\'eorique and Gravitational Wave Science Center,
Universit\'e de Gen\`eve, CH-1211 Geneva, Switzerland}
\begin{abstract}
Local dissipative tails first enter nonspinning compact-binary dynamics at
fifth post-Newtonian order. After the near- and far-zone poles cancel in
the conservative mass tail, a residual infrared pole produces a divergent
scattering time delay. The angular-momentum tail rotates the outgoing
asymptote. Both effects occur with zero net loss of mechanical energy or
angular momentum. At leading post-Newtonian order for each angular-momentum
tail, the conservative part of the scattering angle fixes the dissipative part, and a
recurrence determines all higher post-Minkowskian coefficients from the
lowest orders.
\end{abstract}
\maketitle

\section{Introduction}

Gravitational waves can scatter off the quasi-static, long-range gravitational field of
their source, and these scattering processes (henceforth, \emph{tails})
modify both the emitted waveform and the dynamics of the source.

The name \emph{tail} originally referred to the part of a pulse that
arrives after the direct wave. Radiation scattered by the mass monopole
can reach the observer with a delay, so the waveform at a given retarded
time depends on the past history of the source. The original 1988
calculation showed that radiation scattered back onto the source also
produces a hereditary term in its equations of motion~\cite{Blanchet:1987wq}.
The corresponding tail in the
radiative multipole moments was subsequently derived in Ref.~\cite{Blanchet:1992br}.

We now specialize to compact binaries with component masses $m_1$ and $m_2$
and rest-mass sum $M=m_1+m_2$. For a quasicircular orbit, the
leading mass-quadrupole tail enters the waveform at relative
1.5 post-Newtonian (PN) order~\cite{Wiseman:1993aj,Blanchet:2013haa}.\footnote{By the virial theorem,
$v^2\sim GM/r$ for a bound binary, so relative $n$PN corrections scale as
$(v/c)^{2n}\sim [GM/(rc^2)]^n$. We set $c=1$ in the rest of the paper.} In the
orbital dynamics, the leading tail enters at 4PN~\cite{Blanchet:1987wq}, where
its time-symmetric part gives a nonlocal contribution to the conservative
action~\cite{Foffa:2011np,Damour:2014jta,Galley:2015kus}.

At this order, the near-zone infrared (IR) pole
cancels against the ultraviolet (UV) pole of the far-zone mass-quadrupole
tail in the conservative binary dynamics~\cite{Porto:2017dgs,Bernard:2017bvn,Foffa:2019yfl}. In dimensional
regularization the conservative near-zone calculation develops an
infrared pole when the potential expansion is extended to large
distances. The far-zone tail integral develops an ultraviolet pole when
the multipole expansion is extended to short distances. Matching the two
descriptions removes the contribution counted in both regions.
Equations~(4.6)--(4.7) of Ref.~\cite{Damour:2014jta}
show how adding the time-symmetric tail Hamiltonian to the instantaneous
near-zone Hamiltonian cancels the dependence on the arbitrary matching scale.

The local dissipative term in the in-in mass-tail action~\cite{Porto:2026fsd}
appears to spoil this cancellation. It contains a
pole proportional to $E_-=E_1-E_2$, the difference between the mass
monopoles on the two branches, and first contributes to the binary
dynamics at 5PN. This apparent mismatch was the starting point of our
investigation. We find out that the associated divergence is an IR
one, while the UV part of the far-zone pole is associated to the conservative part of the action, and canceled by the near zone, as expected.
So the near-fare pole cancelation is preserved, and the remaining dimensional pole is an IR effect of the far-zone dynamics.

Effective field theory calculations have derived the tail contribution
to radiation reaction~\cite{Foffa:2011np,Galley:2015kus} and the
conservative mass-tail action for electric and magnetic multipoles of
arbitrary rank~\cite{Almeida:2021xwn}. We use \emph{tail}
here in a broader sense to denote the scattering of gravitational
radiation off the quasistatic field sourced by a conserved
charge~\cite{Almeida:2023yia}.
The two charges of interest are the total energy $E$, or source mass monopole, and
the angular momentum, or current dipole ${\bm L}$. Scattering off the current
dipole is local in time at the order considered here and produces no
late-time tail, hence the name \emph{failed tail}~\cite{Porto:2024cwd,Almeida:2026clf}.

We focus on the local dissipative terms that these two processes induce
in the dynamics of a nonspinning binary at fifth post-Newtonian (5PN)
order. In the in-in action each term is proportional to the difference
of the corresponding charge between the two branches. Varying that
difference induces the transformation generated by the charge. The source energy $E$ generates a translation along the orbit in time, while the
current dipole generates a rotation in the orbital plane.
Reference~\cite{Brunello:2026mkv} notes after
Eq.~(II.27) that terms involving $\dot E_-$ or $\dot{\bm L}_-$ can be removed by a reparametrization
of time or a time-dependent rotation, respectively. For the two local terms considered here,
the contributions to the rates of change of mechanical energy and
angular momentum are total time derivatives. On a bound orbit these
Schott terms return to their initial values after one period, giving
zero orbit-averaged loss from either interaction. For the full 5PN
failed tail, the vanishing averaged energy loss was derived in
Eq.~(4.32) of Ref.~\cite{Porto:2024cwd}, and conserved
expressions for both charges of the binary were subsequently given in
Ref.~\cite{Porto:2026fsd}.

In a scattering encounter the Schott terms likewise vanish on both
asymptotes. Matching the incoming trajectories fixes a common origin
of time and azimuth, so that the accumulated shift in either quantity
appears on the outgoing trajectory. For the mass tail,
we use the time delay defined in Ref.~\cite{Porto:2026fsd} from the
transit time across a large sphere at fixed incoming speed and impact
parameter. The dissipative local term shifts the outgoing crossing time by a
divergent amount proportional to the leading radiated energy
and leaves the scattering angle unchanged.
For the angular-momentum tail,
the rotation preserves the separation at each instant and changes the
direction of the outgoing velocity. The accumulated rotation thus gives
a dissipative contribution to the scattering angle.

For each of the four families of angular-momentum tails, the integral
that gives the rotation also determines the conservative action.
At leading PN order for each family, the dissipative contribution to
the angle at order $G^m$ is therefore $2/(m-1)$ times the conservative
one. Evaluating the rotation on the Newtonian hyperbola gives a second
relation, now between post-Minkowskian (PM) orders. For a multipole pair
first contributing at $n$PN, its full-angle coefficients from 4PM
through $n$PM determine all higher orders, and the even coefficients
vanish above $2n$PM. For the 5PN mass quadrupole the 4PM and 5PM
coefficients suffice, and the last even term is at 10PM.

In Sec.~\ref{sec:mass} we separate the ultraviolet and infrared poles of
the mass tail. In Sec.~\ref{sec:time} we investigate the resulting scattering
time delay and examine its relation to the infrared phase of the waveform.
Section~\ref{sec:failed} treats the rotation induced by the angular-momentum
tail, and Sec.~\ref{sec:pm} derives the PM relations for the scattering
angle. We conclude in Sec.~\ref{sec:conclusions}. Appendices~\ref{app:orbit}
and~\ref{app:impulse} give the rotation integral on the Newtonian hyperbola
and an independent check of the angle from the impulse, respectively.

\section{Mass-quadrupole tail in the in-in action}
\label{sec:mass}

To determine which part of the far-zone pole cancels against the
near-zone pole, we separate the conservative and dissipative contributions
to the mass-quadrupole tail. Setting $\ii_{AB}(\omega)\equiv I_A^{ij}(-\omega)I_B^{ij}(\omega)$, the in-in action of
Ref.~\cite{Porto:2026fsd}, Eq.~(2.12), reads
\begin{equation}
 \Gamma_{EII} = \frac{G^2}{5}\int_\omega\omega^6
 \left\{2E_+\ii_{-+}\big[K(\omega)+i\pi\,{\rm sgn}(\omega)\big]
                   -E_-\ii_{++}K(\omega)\right\}.\label{eq:massact}
\end{equation}

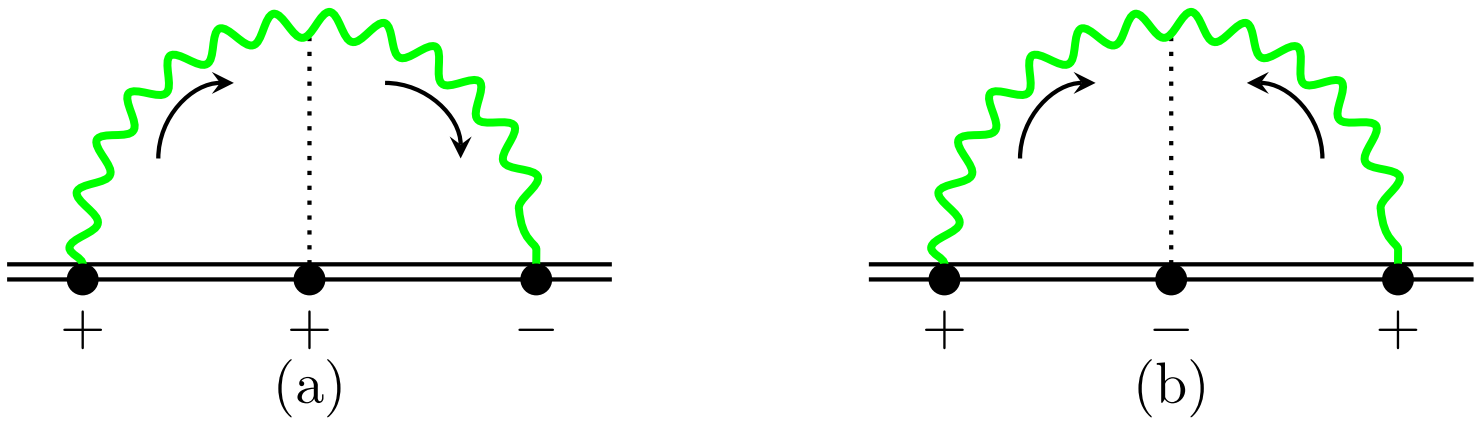
\begin{figure}[!h]
\centering
\begin{tikzpicture}
  \foreach \offset/\panel/\centersign/\rightsign in
    {0/a/+/{-},5.7/b/{-}/+} {
    \begin{scope}[xshift=\offset cm]
      \draw[thick] (0,0) -- (4,0);
      \draw[thick] (0,-0.1) -- (4,-0.1);
      \draw[thick,dotted] (2,0) -- (2,1.5);
      \draw[green,line width=1.5pt,decorate,decoration=snake]
        (0.5,0) arc (180:0:1.5);
      \foreach \x/\branchsign in {0.5/+,2/\centersign,3.5/\rightsign}
        \fill (\x,-0.1) circle (3pt) node[below=2pt] {$\branchsign$};
      \draw[thick,-stealth] (1,0.7) arc (180:90:0.5);
      \node at (2,-0.82) {(\panel)};
    \end{scope}
  }
  \draw[thick,-stealth] (2.5,1.2) arc (90:0:0.5);
  \draw[thick,-stealth,xshift=5.7cm] (3,0.7) arc (0:90:0.5);
\end{tikzpicture}
\caption{The arrows give the orientation of the retarded radiation
propagators (wavy lines). The dotted line denotes the quasi-static field.
In (a) radiation propagates from one
outer insertion to the other. Exchanging the outer insertions gives the
second placement of the minus index. In (b) both radiation lines point
toward the quasi-static leg.}
\label{fig:tail-orientations}
\end{figure}

The Keldysh indices $+$ and $-$ label the average $X_+=(X_1+X_2)/2$
and difference $X_-=X_1-X_2$ of a source moment on the forward and
backward branches of the in-in contour. Here $\epsilon\equiv d-3=-2\epsilon_{\rm PR}$ in the notation of Ref.~\cite{Porto:2026fsd}.
The kernel
\begin{equation}
 K(\omega)=-\frac{1}{\epsilon}+\frac{41}{30}
             -\log\frac{\omega^2}{\bar\mu^2}
\end{equation}
shows the connection between the pole and the nonlocal part of the action \cite{Foffa:2011np,Galley:2015kus}.

A single dimensional regulator in Eq.~\eqref{eq:massact} obscures the
origin of the pole multiplying $E_-$. To identify it we retain the
propagator prescriptions in the two diagrams in Fig.~\ref{fig:tail-orientations}. The scalar integral relevant
to the pole after tensor reduction is
\begin{equation}
 J_{XY}(\omega)=\int_{\bm p,\bm q}
 \frac{G_X(\omega,\bm p)G_Y(\omega,\bm q)}{(\bm p-\bm q)^2},
 \qquad G_{R,A}(\omega,\bm p)=\frac{1}{\bm p^2-(\omega\pm i0)^2},
 \qquad \int_{\bm p}=\int\frac{\dd^d p}{(2\pi)^d}.
\end{equation}
Terms in which a propagator cancels are finite or scaleless at $d=3$.
When the minus label is on a quadrupole [Fig.~\ref{fig:tail-orientations}(a)], both retarded lines carry
frequency $\omega$ along the radiation path. When the minus label is on
the monopole [Fig.~\ref{fig:tail-orientations}(b)], the two lines meet at the quasi-static leg with opposite frequencies,
as in Fig.~6 and Eq.~(III.9) of Ref.~\cite{Brunello:2026mkv}.
Since $G_R(-\omega,\bm q)=G_A(\omega,\bm q)$, the pole terms before
integration have the same overall sign,
\begin{equation}
 \Gamma_{EII}^{\rm pole}=\frac{32\pi^2G^2}{5}
 \int_\omega\omega^6
 \left[2E_+\ii_{-+}J_{RR}+E_-\ii_{++}J_{RA}\right]_{\rm pole}.
 \label{eq:diagrams}
\end{equation}

The conservative response is fixed by the difference of an ordinary action
on the two branches. In particular, the branch difference of the product
$EI^{ij}(-\omega)I^{ij}(\omega)$ is
$E_+(\ii_{-+}+\ii_{+-})+E_-\ii_{++}$ at linear order. This expression
is even in $\omega$ and selects $\operatorname{Re}J_{RR}$ under the
frequency integral. Completing this branch difference in
Eq.~\eqref{eq:diagrams} leaves $E_-\ii_{++}(J_{RA}-\operatorname{Re}J_{RR})$.
The distinction is particularly simple in position space. At $d=3$
the massless static propagator is $1/(4\pi r)$ and the two radiation
propagators are $e^{\pm i\omega r}/(4\pi r)$. With radial cutoffs
understood and $\omega\ne0$, one obtains
\begin{align}
 16\pi^2\operatorname{Re}J_{RR}
 &=\int_0^\infty\frac{\dd r}{r}\cos(2\omega r),\\
 16\pi^2(J_{RA}-\operatorname{Re}J_{RR})
 &=\int_0^\infty\frac{\dd r}{r}\big[1-\cos(2\omega r)\big].
\end{align}
The first integral diverges logarithmically at the origin. In the second,
the integrand vanishes linearly at the origin and the constant in brackets
gives a logarithm at infinity. The imaginary part of $J_{RR}$ is
proportional to the integral of $\sin(2\omega r)/r$ and is finite.

Writing $K_X$ for $K$ with its pole labeled by $X=\UV,\IR$, the action
separates as
\begin{align}
 \Gamma_{EII}^{\cons}
 &=\frac{G^2}{5}\int_\omega\omega^6
       (2E_+\ii_{-+}+E_-\ii_{++})K_{\UV}(\omega),\\
 \Gamma_{EII}^{\diss}
 &=\frac{2G^2}{5}\int_\omega\omega^6
       \left[i\pi\,{\rm sgn}(\omega) E_+\ii_{-+}
                   -E_-\ii_{++}K_{\IR}(\omega)\right].\label{eq:massdiss}
\end{align}
In this convention the finite terms are those of Eq.~\eqref{eq:massact}.
The net $-1/\epsilon$ in the $E_-$ coefficient thus resolves into
$1/\epsilon_{\UV}-2/\epsilon_{\IR}$. In what follows, dissipative denotes
the remainder after subtracting the conservative branch difference. The
usual quadrupole response proportional to $i\,{\rm sgn}(\omega)$ plays
no role in the variation with respect to $E_-$ and is not the subject of our investigation.

\section{Mass monopole and scattering time}
\label{sec:time}

We can follow the effect of the $E_-$ pole on both the mechanical
balance laws and the scattering time delay by writing its contribution
to Eq.~\eqref{eq:massdiss} in the time domain,
\begin{equation}
 \Gamma_f=\int\dd t\,E_-(t)f(t),\qquad
 f(t)=\frac{2G^2}{5\epsilon_{\IR}}I_{+ij}^{(3)}(t)I_{+ij}^{(3)}(t),
 \label{eq:f}
\end{equation}
where a superscript in parentheses denotes a time derivative. It is convenient to
derive the equations for general $f$, which can also be a functional of
the past history of the plus variables. It is held fixed in the minus
variation and evaluated on the unperturbed orbit to first order.

\subsection{Equations of motion and balance laws}

Let $\mu=m_1m_2/M$ and $\bm v=\dot{\bm r}$ in the
center-of-mass frame. To the required order $E=M+E_{\rm N}$, where
\begin{equation}
 E_{\rm N}=\tfrac12\mu v^2-GM\mu/r,\qquad
 \LN=\mu\bm r\times\bm v,\qquad
 \aN=-GM\bm r/r^3 .
\end{equation}
The rest masses cancel in the branch difference and this is why the $E_-$ term is irrelevant at 4PN. Suppressing plus labels
on the physical orbit, one has
$E_-=\mu(\bm v\cdot\dot{\bm r}_--\aN\cdot\bm r_-)$.
Varying Eq.~\eqref{eq:f} and order reducing the acceleration gives
\begin{equation}
 \delta\bm a_f=-\frac{\dd}{\dd t}(f\bm v)-f\aN
              \simeq-\dot f\bm v-2f\aN . \label{eq:af}
\end{equation}
Both terms enter the work, whereas only the
velocity term contributes to the torque. Hence
\begin{equation}
 \dot E_{\rm N}=-\frac{\dd}{\dd t}(\mu f v^2),\qquad
 \dot{\bm L}_{\rm N}=-\frac{\dd}{\dd t}(f\LN). \label{eq:schottmass}
\end{equation}
In taking the derivatives on the right one uses the Newtonian equations.
The quantities in parentheses are the Schott terms to be added to the
mechanical charges. For periodic $f$ they return to their initial values
after an orbital period, and bounded Schott terms give zero long-time
averaged rates. On a scattering orbit $I^{(3)}_{ij}$ vanishes at both
ends. The contribution of $f$ to the integrated energy and angular
momentum losses therefore vanishes. This cancellation also follows from
the multipolar balance laws in Eqs.~(IV.23)--(IV.25) of
Ref.~\cite{Brunello:2026mkv}. For the
$E_-$ insertion, the energy balance involves $\dot E$, which vanishes
on the unperturbed orbit, and the angular-momentum balance involves the
variation of $E$ under a rotation, which vanishes because $E$ is a scalar.

This result has a canonical formulation. Where the source energy satisfies
$E=M+H$ on each branch~\cite{Amalberti:2023ohj}, the perturbation is
$\int\dd t\,f[H]_-$, with $E_-=[H]_-=H_1-H_2$. Since $M$ is constant, $E$ generates the
Hamiltonian flow of $H$, which the perturbation rescales by $1-f$. The relevant brackets for the direct
changes in the charges are $\{H,H\}=0$ and $\{H,J^i\}=0$, the latter
following from rotational invariance. This accounts for the vanishing
integrated losses when the endpoint Schott terms agree, including for a
hereditary $f$. For a nonspinning binary the binding
energy is one post-Newtonian (PN) order down from the rest mass~\cite{Blanchet:2013haa}, so that
the $E_-$ insertion in the 4PN quadrupole tail first contributes at 5PN.
The conservative identification of $E_-$ with the branch difference of
$H_{\rm N}+H_{\rm 1PN}+H_{\rm 2PN}$ extends the charge argument through
7PN for this insertion. At 7.5PN the evolution of the monopole and
iterations of the leading radiation reaction enter the counting.

\subsection{Time delay}

\begin{figure}[htbp]
\centering
\includegraphics[width=0.86\linewidth]{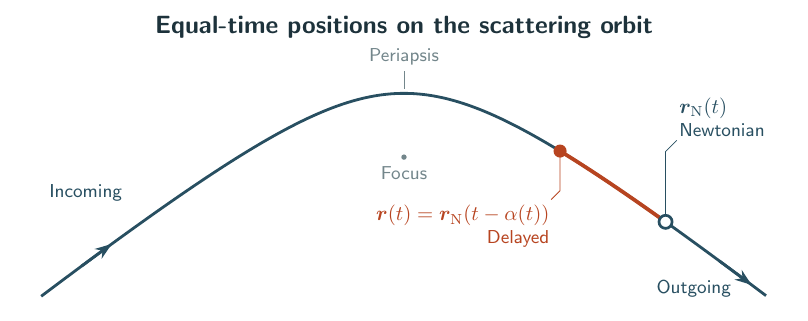}
\caption{\label{fig:time-shift}Time shift induced by the $E_-$ term in
Eq.~\eqref{eq:clock}. At the same coordinate time $t$, the Newtonian
binary is at the open circle and the perturbed binary is at the filled
circle. For the positive $\alpha(t)$ shown, the latter occupies the point
the Newtonian binary passed $\alpha(t)$ earlier.}
\end{figure}

Let $\rN(\tau)$ be a Newtonian orbit with
the same incoming data and write
\begin{equation}
 \bm r(t)=\rN\big(t-\alpha(t)\big),\qquad
 \alpha(t)=\int_{-\infty}^t\dd t'\,f(t'). \label{eq:clock}
\end{equation}
Indeed, with $\tau=t-\alpha$, differentiating twice gives
$\bm a=\dot\tau^2\aN+(\ddot\tau/\dot\tau)\bm v$, which reproduces
Eq.~\eqref{eq:af} at first order. The displacement at fixed time is
$-\alpha(t)\dot{\bm r}_{\rm N}(t)$. An integrable $f$ that vanishes asymptotically
can therefore shift the time of arrival while preserving both asymptotic
velocity directions, as illustrated in Fig.~\ref{fig:time-shift}.

For a definition of the delay at fixed incoming impact parameter $b$ and
speed $\vinf$, let $T_\pm$ denote the outgoing $(+)$ and incoming $(-)$
crossings of a sphere of radius $R$. The free transit time subtracted
from $T_+-T_-$ is $2\sqrt{R^2-b^2}/\vinf$~\cite{Porto:2026fsd}. Comparing
with the Newtonian orbit at the same $R$ cancels this subtraction.
Equation~\eqref{eq:clock} gives $T_\pm-T_\pm^{\rm N}=\alpha(T_\pm)$
at first order. Taking the difference before the limit $R\to\infty$ gives
\begin{equation}
 \delta\tau_f=\int_{-\infty}^{\infty}\dd t\,f(t),\qquad
 \delta\tau_{\rm scatt}^{\IR}=\frac{2G}{\epsilon_{\IR}}E_{\rm rad},
 \qquad \delta\chi^{\IR}=0, \label{eq:delay}
\end{equation}
where $E_{\rm rad}=(G/5)\int\dd t\, I^{(3)}_{ij}I^{(3)}_{ij}$
is the leading quadrupole energy radiated in the encounter. The sign
convention assigns a positive delay to a later outgoing crossing.

The Newtonian reference orbit itself has a logarithmical-divergent time delay;
to compare with the tail dissipative one, we evaluate the Newtonian delay in dimensional regularization as well.
The Newtonian potential per unit reduced mass and the energy relation are
\begin{equation}
 V_d(r)=-\frac{GM}{r}\left(\frac{\ell}{r}\right)^\epsilon,
 \qquad v^2=\vinf^2-2V_d(r),
\end{equation}
where $\ell$ is the regularization length. Introduce the auxiliary time
$s(t)=\bm r\cdot\bm v/\vinf^2=t-\alpha_{\rm N}(t)$. For free motion
$s=t$ with the time origin at closest approach. On the Newtonian
orbit, $\bm r\cdot\dot{\bm v}=(1+\epsilon)V_d$ gives
\begin{equation}
 f_{\rm N}^{(d)}(t)\equiv\dot\alpha_{\rm N}(t)
 =1-\dot s=-\frac{(1-\epsilon)GM\ell^\epsilon}{\vinf^2 r^{1+\epsilon}} .
\end{equation}
At fixed $\epsilon>0$, $s(T_+)-s(T_-)$ approaches the free transit time
as $R\to\infty$. The Newtonian delay is therefore the integral of
$f_{\rm N}^{(d)}$ over the two legs. Using $r(t)\sim\vinf|t|$ on each
leg, we obtain
\begin{equation}
 \left.\tau_{\rm scatt}^{\rm N}\right|_{\rm pole}
 =-\frac{2GM}{\vinf^3\epsilon_{\IR}},
 \label{eq:newtonian-delay-dr}
\end{equation}
to be compared with the local $E_-$ tail delay in Eq.~\eqref{eq:delay}.
The Newtonian integrand is finite at fixed $t$ as $\epsilon\to0$. Its
$1/|t|$ falloff produces the pole upon integration along the asymptotes.\footnote{Equations
(C.18)--(C.19) of Ref.~\cite{Porto:2026fsd} identify the
Newtonian logarithm. Equation (C.22) subtracts it with a time cutoff on
the perturbed outgoing orbit. This prescription does not subtract the
local $E_-$ tail delay in Eq.~\eqref{eq:delay}.}
For the local $E_-$ tail the pole is already present in $f(t)$ in
Eq.~\eqref{eq:f}, and the time integral of its residue converges to
$2G E_{\rm rad}$. Since this term gives
$\Delta E=\Delta\bm L=0$ and $\delta\chi^{\IR}=0$, a shift of the outgoing
time origin suffices to absorb the pole in the coordinate-time delay.
Indeed, $t'=t-\alpha(t)$ in Eq.~\eqref{eq:clock} agrees with $t$ on the
incoming asymptote and subtracts $\alpha(+\infty)=\delta\tau_{\rm scatt}^{\IR}$
from the outgoing crossing time.

The mass-tail pole also appears in the universal infrared phase derived
by Weinberg~\cite{Weinberg:1965nx}. For a compact source, the graviton
emission amplitude on branch $a$ takes the form~\cite{Goldberger:2009qd,Almeida:2021jyt}
\begin{equation}
 \mathcal A_a(\omega)=e^{i\omega\lambda E_a}\overline{\mathcal A}_a(\omega),
 \qquad \lambda=\frac{2G}{\epsilon_{\IR}} .
\end{equation}
The phase cancels from $|\mathcal A_a|^2$ and hence from the radiated
energy. In the in-in action, the product $\mathcal A_2^*\mathcal A_1$
carries the relative phase $e^{i\omega\lambda E_-}$. This factor equals
unity when the branches coincide, but its variation
$i\omega\lambda\,\delta E_-$ survives in the physical limit.

\section{Angular-momentum tail}
\label{sec:failed}

The $E_-$ term shifts the binary along its orbit because the source energy
generates time translations. Since angular momentum generates rotations,
it is natural to ask whether the corresponding $L_-$ term rotates the
orbit and thereby changes the scattering angle.

We write the current dipole as the antisymmetric tensor
$L^{ij}=\epsilon^{ijk}L^k$, where $\bm L$ is the source angular momentum
and $\epsilon^{123}=+1$. For radiation scattered by this dipole, the quadrupole
tail is local and infrared finite. This interaction is usually referred
to as the failed tail~\cite{Porto:2024cwd,Almeida:2026clf}.

The coupling that generates the rotation can be read from the in-in
action at first order in the minus variables~\cite{Porto:2024cwd},
\begin{equation}
 \Gamma_{\FT}=-\frac{G^2}{30}\int\dd t\,
 \left(2L_+^{kl}I_{-,kj}^{(4)} I_{+,jl}^{(3)}
              -L_-^{kl} I_{+,kj}^{(4)} I_{+,jl}^{(3)}\right).
 \label{eq:ftact}
\end{equation}
The $L_+$ and $L_-$ terms have the index placements of
Fig.~\ref{fig:tail-orientations}(a) and (b), respectively.
As for the mass tail, we separate Eq.~\eqref{eq:ftact} into the
conservative branch difference and the dissipative remainder,
\begin{align}
 \Gamma_{\FT}^{\cons}
 &=-\frac{G^2}{30}\int\dd t\,
 \left(2L_+^{kl}I_{-,kj}^{(4)}I_{+,jl}^{(3)}
       +L_-^{kl}I_{+,kj}^{(4)}I_{+,jl}^{(3)}\right),\label{eq:ftcons}\\
 \Gamma_{\FT}^{\diss}
 &=\frac{G^2}{15}\int\dd t\,L_-^{kl}I_{+,kj}^{(4)}I_{+,jl}^{(3)}
 =-\int\dd t\,\bm L_-\cdot\Om(t).\label{eq:omega}
\end{align}
Here $\Omega^i=(G^2/15)\epsilon^{ikl}I_{+,kj}^{(3)}I_{+,lj}^{(4)}$.
The single-branch conservative action underlying Eq.~\eqref{eq:ftcons}
was also obtained from the Fokker action in Eq.~(1.1) of
Ref.~\cite{Henry:2023sdy}.

\subsection{Balance laws and rotation generator}

At Newtonian order $\bm L_-=\mu(\bm r_-\times\bm v+
\bm r\times\dot{\bm r}_-)$. Varying Eq.~\eqref{eq:omega} at fixed
$\Om(t)$ gives
\begin{equation}
 \delta\bm a_{\FT}=-\bm v\times\Om+\frac{\dd}{\dd t}(\Om\times\bm r)
 =\dot{\Om}\times\bm r+2\Om\times\bm v . \label{eq:aft}
\end{equation}
The second term is perpendicular to the velocity. Contracting with
$\mu\bm v$ for the work and taking the moment about the origin for
the torque yields
\begin{align}
 \dot E_{\rm N}&=\frac{\dd}{\dd t}(\Om\cdot\LN),\\
 \dot{\bm L}_{\rm N}&=\frac{\dd}{\dd t}
       \big[\mu\bm r\times(\Om\times\bm r)\big]+\Om\times\LN .
 \label{eq:torque}
\end{align}
For a nonspinning binary, reflection symmetry in the orbital plane
requires the axial vector $\Om$ to be parallel to $\LN$. Thus the last
term in Eq.~\eqref{eq:torque} vanishes. The conserved combinations are
\begin{equation}
 E_{\rm N}-\Om\cdot\LN,\qquad \LN-\mu r^2\Om.
 \label{eq:ftschott}
\end{equation}
The Schott contributions are periodic on a Newtonian ellipse. On a
hyperbola $I^{(3)}_{ij}=O(r^{-2})$ and $I^{(4)}_{ij}=O(r^{-3})$ at large
separation, so both Schott contributions vanish at the endpoints. The
direct dissipative failed-tail contributions to the net losses are
therefore $\Delta E=\Delta\bm L=0$ in both cases.
For the full quadrupolar failed tail, the corresponding corrections to
the binary energy and angular momentum are given in Eqs.~(4.24) and
(4.27) of Ref.~\cite{Porto:2026fsd}. For a generic
multipolar source the integrated failed-tail energy loss still vanishes,
whereas the angular-momentum loss can be nonzero~\cite{Brunello:2026mkv}.

The same conclusion follows from the identification of the current dipole
with the total angular momentum~\cite{Amalberti:2023ohj}. In canonical variables
for a nonspinning binary $\bm J=\bm r\times\bm p$ generates rotations.
Putting $\bm L_-=[\bm J]_-$ in Eq.~\eqref{eq:omega} gives a perturbing
Hamiltonian $+\Om(t)\cdot\bm J$ in the minus variation. Hence
\begin{equation}
 \dot F|_{\Omega}=\Omega^i\{F,J^i\},\qquad
 \dot H|_{\Omega}=0,\qquad
 \dot{\bm J}|_{\Omega}=\Om\times\bm J ,
\end{equation}
where we used the rotation algebra and $\{H,J^i\}=0$~\cite{Damour:2000kk}.
The magnitude of $\bm J$ is conserved even for a nonzero torque of this
form. For the planar binary the vector itself is conserved. In particular
$\bm v=\bm p/\mu+\Om\times\bm r$ at leading order. Substitution of
$\bm p=\mu(\bm v-\Om\times\bm r)$ into $H_{\rm N}$ and $\bm J$ gives
precisely Eq.~\eqref{eq:ftschott}. The generator argument extends to
conservative PN corrections that preserve the charge identification and
the plane of motion, including the relative 1PN and 2PN corrections to
this 5PN interaction. Through 7PN, the tail-induced rotation can be
evaluated on a conservative orbit, where the binary's angular momentum
is conserved. Leading radiation reaction carries angular momentum away
at 2.5PN, so its effect on the 5PN rotation first enters at 7.5PN.

\subsection{Asymptotic rotation}

\begin{figure}[htbp]
\centering
\includegraphics[width=0.86\linewidth]{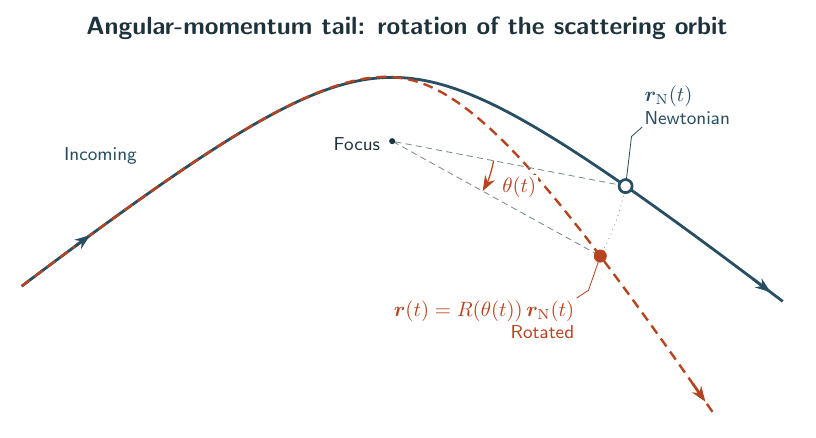}
\caption{\label{fig:orbital-rotation}Rotation induced by the $L_-$ term in
Eq.~\eqref{eq:rotation}. At time $t$, the Newtonian position (open circle)
and the perturbed position (filled circle) lie at the same distance from
the focus and differ in azimuth by $\theta(t)$. The incoming directions
coincide. The outgoing directions differ by $\theta(+\infty)$.}
\end{figure}

Once the incoming trajectories are matched, the change in scattering
angle is the signed angle from the Newtonian outgoing velocity to the
perturbed outgoing velocity.
Write $\Om=\Omega\,\hat{\bm L}$ and let $R(\theta)$ denote a rotation
about the fixed orbital normal, positive in the direction of motion.
Consider the trajectory
\begin{equation}
 \bm r(t)=R(\theta(t))\rN(t),\qquad
 \theta(t)=\int_{-\infty}^t\dd t'\,\Omega(t'). \label{eq:rotation}
\end{equation}
The central force satisfies $\aN(R\bm r)=R\aN(\bm r)$.
Differentiating Eq.~\eqref{eq:rotation} twice reproduces
Eq.~\eqref{eq:aft} up to terms quadratic in $\Om$. The separation is
therefore the Newtonian one at each instant, and the two sphere crossings
used to define the delay occur at the Newtonian times. In the velocity
$\bm v=R\bm v_{\rm N}+\Om\times\bm r$, the second term tends to zero
on both asymptotes. The incoming velocities coincide and the outgoing
velocity is rotated by $\theta(+\infty)$, as illustrated in
Fig.~\ref{fig:orbital-rotation}. For the full signed
scattering angle $\chi$, the result is
\begin{equation}
 \delta\chi_{\FT}^{\diss}=\int_{-\infty}^{\infty}\dd t\,\Omega(t)
 =\frac{G^2}{15}\hat L^i\epsilon^{ikl}
      \int_{-\infty}^{\infty}\dd t\,I_{kj}^{(3)}I_{lj}^{(4)},\qquad
 \delta\tau_{\FT}^{\diss}=0 . \label{eq:ftangle}
\end{equation}
In the mass tail, the $E_-$ term translates the binary along the same
orbit, giving the infrared-divergent time delay of Eq.~\eqref{eq:delay}
with zero change in the scattering angle. Here the $L_-$ term preserves
the crossing times and rotates the outgoing asymptote relative to the
incoming one by an infrared-finite angle. Both effects occur with zero
net loss of mechanical energy and angular momentum.

\section{Post-Minkowskian expansion of the failed-tail angle}
\label{sec:pm}

\subsection{Conservative and dissipative contributions at fixed order}

The same orbital integral determines the conservative action on the
unperturbed orbit and the dissipative rotation in Eq.~\eqref{eq:ftangle}.
This gives a relation between the two contributions to the scattering
angle at each PM order. With $L=|\LN|=\mu b\vinf$, define
$\Theta(E,L)=\tfrac12\int_{-\infty}^\infty\dd t\,\Omega(t)$.
The coefficient of $\bm L_-$ in Eq.~\eqref{eq:ftcons} is $\Om/2$, so
the single-branch conservative action gives
\begin{equation}
 S_{\FT}^{\cons}=\tfrac12\int\dd t\,\LN\cdot\Om=L\Theta,\qquad
 \delta\chi_{\FT}^{\diss}=2\Theta .
 \label{eq:theta}
\end{equation}
To first order in the interaction the conservative correction to the
angle is minus the $L$ derivative of the on-shell perturbing action at
fixed incoming energy~\cite{Bini:2020flp}, hence
\begin{equation}
 \delta\chi_{\FT}^{\cons}=-\Theta-L\partial_L\Theta,\qquad
 \delta\chi_{\FT}^{\tot}=\Theta-L\partial_L\Theta . \label{eq:angles}
\end{equation}
Here the total refers to the conservative and dissipative contributions
from the specified multipole pair.

To extend Eq.~\eqref{eq:theta} to arbitrary rank, write the conservative
action for one pair as $\int\dd t\,\bm L\cdot\bm B$. Denote mass and
current moments by $I_\ell$ and $J_\ell$, and let $A_q$ stand for a
string of $q$ spatial indices. For $\ell\ge2$ the axial vector has two
possible contractions,
\begin{align}
 B^i_{XX}&=G^2g_{XX}\epsilon^{ijk}
 X_{jA_{\ell-1}}^{(\ell+1)}X_{kA_{\ell-1}}^{(\ell+2)},
 && X=I_\ell,\ J_\ell ,\nonumber\\
 B^i_{XY}&=G^2g_{XY}X_{iA_\ell}^{(\ell+2)}Y_{A_\ell}^{(\ell+2)},
 && (X,Y)=(I_{\ell+1},J_\ell),\ (J_{\ell+1},I_\ell).
 \label{eq:Bfamilies}
\end{align}
For the derivative ordering shown, the signed coefficients $g$ follow from
Eqs.~(10)--(13) of Ref.~\cite{Almeida:2026clf}.
Let $\bm B_-$ be the sum of the two terms obtained by varying one
radiative moment at a time. For identical moments the two integrals
agree after integration by parts on the conservative orbit. Both
variations must be retained for mixed moments. In all four families
the $\bm L_+\cdot\bm B_-$ term in the in-in action is entirely
conservative~\cite{Almeida:2026clf}.
Subtracting the conservative part $\Gamma_{\FT}^{\cons}$ gives the
dissipative part,
\begin{align}
 \Gamma_{\FT}^{\cons}&=\int\dd t\,
     (\bm L_+\cdot\bm B_-+\bm L_-\cdot\bm B_+),\nonumber\\
 \Gamma_{\FT}&=\int\dd t\,
     (\bm L_+\cdot\bm B_--\bm L_-\cdot\bm B_+),\qquad
 \Gamma_{\FT}^{\diss}=-2\int\dd t\,\bm L_-\cdot\bm B_+ .
 \label{eq:branchfamilies}
\end{align}
Reflection symmetry fixes $\bm B=B(t)\hat{\bm L}$ for a nonspinning
binary. Equation~\eqref{eq:branchfamilies} therefore generates a rotation
with $\Omega=2B$. Taking $\Theta=\int\dd t\,B(t)$ gives again
$S_{\FT}^{\cons}=L\Theta$ and $\delta\chi_{\FT}^{\diss}=2\Theta$
for each pair, including pairs of different parity and rank.

We organize the expansion in powers of $G$ using the dimensionless quantities
\begin{equation}
 \nu=\mu/M,\qquad x=\frac{GM}{b\vinf^2},\qquad
 P=\nu^2(GM/b)^4\vinf^2=\nu^2\vinf^{10}x^4 .
\end{equation}
For the mass quadrupole $\Theta=P F(x)$, with $F$ regular at $x=0$.
At leading PN order for each multipole pair, the rotation integral on
the Newtonian hyperbola admits a Taylor expansion in $x$ about $x=0$
(Appendix~\ref{app:orbit}). Hence, at fixed incoming energy, the term
$\Theta_m$ of order $G^m$ is proportional to $b^{-m}$.
The incoming momentum $p_{\rm in}$ is fixed
at that energy and $L=b p_{\rm in}$.
Since $L\partial_L\Theta_m=-m\Theta_m$, the terms $\xi_{\FT,m}$ of
order $G^m$ in the angle satisfy
\begin{equation}
 \xi_{\FT,m}^{\cons}=(m-1)\Theta_m,\qquad
 \xi_{\FT,m}^{\diss}=\frac{2}{m-1}\xi_{\FT,m}^{\cons},\qquad
 \xi_{\FT,m}^{\tot}=\frac{m+1}{m-1}\xi_{\FT,m}^{\cons},\quad m\ge4 .
 \label{eq:ratio}
\end{equation}
The 6PN half-angle tests this relation for the four multipole pairs
whose leading contribution enters at that order. We use the conventions of
Ref.~\cite{Brunello:2026mkv},
\begin{equation}
 \frac{\chi}{2}=\sum_m\frac{\chi_j^{(m)}}{j^m},\qquad
 j=\frac{L}{GM\mu},\qquad
 \widetilde\chi^{(m)}=\Gamma_{\rm cm}^{\,m-1}\chi_j^{(m)},\qquad
 \Gamma_{\rm cm}=\frac{E_{\rm cm}}{M},\quad p_\infty=\sqrt{\gamma^2-1},
\end{equation}
where $E_{\rm cm}$ is the incoming value of $E$ in the center-of-mass
frame and $\gamma$ is the incoming relative Lorentz factor. The energy
rescaling cancels in the ratio at each PM order. Table~\ref{tab:sixcheck}
compares the conservative and total coefficients. At 4PM and 5PM these
are the local and retarded entries of Table~III in Ref.~\cite{Brunello:2026mkv}.
At 6PM that table gives only the retarded result. To obtain the
conservative angle independently, we evaluate the conservative action
of Ref.~\cite{Almeida:2026clf} with Newtonian multipole moments on the
hyperbola of Appendix~\ref{app:orbit} and take its negative $L$
derivative at fixed incoming energy.

\begin{table}[htbp]
 \caption{\label{tab:sixcheck}Rescaled half-angle coefficients
 $\widetilde\chi^{(m)}$ for the four failed-tail sectors first entering at 6PN. Each entry is
 divided by $\nu^2 f(\nu)p_\infty^{12-m}$ and, for even $m$, by $\pi$.
 The starred column is calculated from the conservative action.}
 \centering\footnotesize\setlength{\tabcolsep}{3pt}
 \begin{ruledtabular}
 \begin{tabular}{lccccccc}
 & & \multicolumn{2}{c}{4PM} & \multicolumn{2}{c}{5PM} & \multicolumn{2}{c}{6PM}\\
 Pair & $f(\nu)$ & Cons. & Total & Cons. & Total & Cons.$^*$ & Total\\ \hline
 $LI_3I_3$ & $1-4\nu$ & $130923/89600$ & $43641/17920$ & $29312/525$ & $14656/175$ & $266099/2688$ & $266099/1920$\\
 $LJ_2J_2$ & $1-4\nu$ & $9/128$ & $15/128$ & $512/225$ & $256/75$ & $1015/288$ & $1421/288$\\
 $LI_2J_3$ & $1-3\nu$ & $-993/2240$ & $-331/448$ & $-73984/4725$ & $-36992/1575$ & $-26365/1008$ & $-5273/144$\\
 $LI_3J_2$ & $1-4\nu$ & $369/11200$ & $123/2240$ & $512/525$ & $256/175$ & $1411/1008$ & $1411/720$
 \end{tabular}
 \end{ruledtabular}
\end{table}

All four pairs give the total-to-conservative ratios
$5/3$, $3/2$ and $7/5$ at 4PM, 5PM and 6PM, respectively.

\subsection{Recurrence between PM orders}

At its leading PN order, each failed-tail multipole pair contributes to
the scattering angle through the orbital integrals
\begin{equation}
 \begin{aligned}
 J_p(x)&=\int_{-\phi_\infty}^{\phi_\infty}\dd\phi\,W^p
       =\sum_{k=0}^{\infty}a_{p,k}x^k,\\
 W&=\frac b r=x+\sqrt{1+x^2}\cos\phi,\qquad
 \phi_\infty=\frac{\pi}{2}+\arctan x .
 \end{aligned}
 \label{eq:Jp-def}
\end{equation}
Here $\phi$ is the true anomaly measured from pericenter, and
$\pm\phi_\infty$ are its values on the two asymptotes. Appendix~\ref{app:orbit}
derives two recurrences. Equation~\eqref{eq:Jp} expresses $J_p$ in terms
of $J_{p-1}$ and $J_{p-2}$, and Eq.~\eqref{eq:ak} relates the Taylor
coefficients $a_{p,k}$ and $a_{p,k+2}$. Each multipole pair selects a particular combination
of these integrals. We use their recurrences to relate the PM coefficients
of the full scattering angle for each pair, beginning with the mass
quadrupole and then generalizing to all four families.

For the mass quadrupole, the contraction in Appendix~\ref{app:orbit} gives
\begin{equation}
 \Theta=\frac{2P}{15}(15J_6-J_4). \label{eq:J}
\end{equation}
We normalize the coefficients of the full angle by
\begin{equation}
 \delta\chi_{\FT}^{\tot}=\nu^2\vinf^{10}\sum_{m\ge4}C_m x^m . \label{eq:Cdef}
\end{equation}
At fixed incoming energy, $x\propto L^{-1}$, so
$-L\partial_L=x\partial_x$. Equation~\eqref{eq:angles} therefore gives
$\delta\chi_{\FT}^{\tot}=(1+x\partial_x)\Theta$.
Applying this operator to Eq.~\eqref{eq:J} and collecting powers of $x$ gives
\[
 \boxed{C_m=\frac{2(m+1)}{15}
 \bigl(15a_{6,m-4}-a_{4,m-4}\bigr),\qquad m\ge4.}
\]
Setting $p=6$ in Eq.~\eqref{eq:orbital-coefficients} gives
$a_{4,k}=(6-k)a_{6,k}/(5+k)$, so that
$C_m=2(16m+5)a_{6,m-4}/15$. Using the recursion for $a_{6,k}$
in Eq.~\eqref{eq:ak} and evaluating directly $C_4$, $C_5$, we obtain
\begin{equation}
 C_{m+2}=\frac{(10-m)(m+3)(16m+37)}{(m-3)(m-2)(16m+5)}C_m ,
 \qquad C_4=\frac{23\pi}{8},\qquad C_5=\frac{1088}{15}.
 \label{eq:rec}
\end{equation}
The initial values $C_4$ and $C_5$ follow from $a_{6,0}$ and $a_{6,1}$
in Appendix~\ref{app:orbit} and fix the even and odd sequences, respectively.
The even sequence terminates at 10PM because the numerator vanishes
at $m=10$. The odd sequence extends to arbitrarily high PM order.
Table~\ref{tab:pm} gives our predictions through 13PM.
\begin{table}[htb]
 \caption{Coefficients of the full scattering angle for the 5PN
 mass-quadrupole failed tail, in the normalization of Eq.~\eqref{eq:Cdef}.
 The 4PM and 5PM coefficients are the inputs to Eq.~\eqref{eq:rec},
 which predicts all entries from 6PM onward.}
 \label{tab:pm}
 \begin{ruledtabular}
 \begin{tabular}{cccc}
 $m$ (even)& $C_m$ & $m$ (odd) & $C_m$\\ \hline
 4 & $23\pi/8$ & 5 & $1088/15$\\
 6 & $707\pi/8$ & 7 & $3328/5$\\
 8 & $2793\pi/8$ & 9 & $19072/15$\\
 10 & $2541\pi/8$ & 11 & $46336/105$\\
 12 & $0$ & 13 & $-4544/45$
 \end{tabular}
 \end{ruledtabular}
\end{table}

The first prediction of the recurrence, $C_6=707\pi/8$ from $C_4=23\pi/8$,
agrees with the value extracted independently from the impulse in
Appendix~\ref{app:impulse}. Table~III of
Ref.~\cite{Brunello:2026mkv} gives the
same result in the retarded $LI_2I_2$ sector, with a 6PM half-angle
coefficient of $707\pi/16$ in the $\nu^2p_\infty^4$ column.

The current quadrupole illustrates how the recurrence changes with the
multipole pair. Its rotation integral is proportional to
$6J_6+10xJ_7-3J_8$. The identity
$8J_8=15xJ_7+7J_6$ reduces this combination to $(4J_6+7J_8)/3$.
There is a finite reduction of this kind for every pair. In what
follows $n$ denotes the PN order at which the pair first enters, and
the orbital integrals are evaluated in three spatial dimensions. With
$X_a=m_a/M$ and $\sigma_q=X_2^{q-1}+(-1)^qX_1^{q-1}$, the PN order and
the mass factor $f$ for the four families are
\begin{equation}
 \begin{array}{c|cccc}
 & LI_\ell I_\ell & LJ_\ell J_\ell & LI_{\ell+1}J_\ell & LI_\ell J_{\ell+1}\\ \hline
 n & \ell+3 & \ell+4 & \ell+4 & \ell+4\\
 f & \sigma_\ell^2 & \sigma_{\ell+1}^2 & \sigma_{\ell+1}^2
   & \sigma_\ell\sigma_{\ell+2}
 \end{array}
\end{equation}
For each pair define
\begin{equation}
 P_n=\nu^2 f\,\vinf^{2n}x^4,\qquad
 \Theta=P_n F(x),\qquad \delta\chi_{\FT}^{\tot}
 =P_n\sum_{m\ge4}C_m x^{m-4}. \label{eq:sectorNorm}
\end{equation}
Appendix~\ref{app:orbit} gives
\begin{equation}
 F(x)=\sum_{s=0}^{D}b_s J_{4+2s}(x),\qquad
 C_m=(m+1)\sum_{s=0}^{D}b_s a_{4+2s,m-4},\qquad D=n-4 .
 \label{eq:finiteBasis}
\end{equation}
The integrals in this sum have a common dependence on PM order up to a
polynomial $Q$ specific to the pair. Explicitly,
\begin{equation}
 C_m=K_{n,m}Q(m),\qquad
 K_{n,m}=\frac{2^{m+1-n}\sqrt{\pi}\,\Gamma((m+3)/2)}
                {\Gamma(m-3)\Gamma(n+1-m/2)},\qquad \deg Q\le n-4 .
 \label{eq:kernel}
\end{equation}
For even $m$, $C_m$ is a rational multiple of $\pi$, and for odd $m$ it is
rational, as in the Newtonian tidal integral in Eq.~(6.25) of
Ref.~\cite{Bini:2020flp}.
Shifting $m$ by two in the gamma functions gives the general recurrence
\begin{equation}
 (m-3)(m-2)Q(m)\,C_{m+2}
 =(2n-m)(m+3)Q(m+2)\,C_m,\qquad m\ge4 . \label{eq:generalRec}
\end{equation}
For the mass quadrupole
$Q(m)=2(16m+5)/15$ and Eq.~\eqref{eq:generalRec} reduces to
Eq.~\eqref{eq:rec}. For the current quadrupole,
$F=2(4J_6+7J_8)/135$ gives $Q(m)=2(m+1)(m+23)/45$.

For each of the four sectors first entering at 6PN, evaluating the
rotation integral with Newtonian multipole moments on the unperturbed
Keplerian hyperbola (Appendix~\ref{app:orbit}) fixes $Q(m)$ directly.
At $n=6$ and $m=4$,
Eq.~\eqref{eq:generalRec} gives $C_6/C_4=28Q(6)/Q(4)$.
Applying this ratio to the retarded 4PM half-angle coefficient for each
sector in Table~III of Ref.~\cite{Brunello:2026mkv}
reproduces the corresponding retarded 6PM entry. For the
current quadrupole it gives $5684/135$, equal to the ratio
$(1421/288)/(15/128)$ of the two entries.
The reciprocal gamma function in Eq.~\eqref{eq:kernel} vanishes for
even $m>2n$.
For odd $m$ the gamma function has a half-integer argument and any
nonzero $Q$ gives an infinite odd sequence.

If $Q(m)$ is unknown, one can still predict every higher PM coefficient
from $C_4,\ldots,C_n$ for a sector first entering at $n$PN. Since
$K_{n,m}\ne0$ for $4\le m\le n$, the $n-3$ values $C_m/K_{n,m}$
determine the polynomial $Q$ of degree at most $n-4$ by interpolation.
The same polynomial fixes both the even and the odd sequences. At
$n=6$, $C_4$, $C_5$ and $C_6$ therefore suffice. The third finite
difference of $Q$ vanishes, giving the first prediction at 7PM,
\begin{equation}
 C_7=\frac{4096}{175\pi}C_6-28C_5+\frac{16384}{75\pi}C_4 .
 \label{eq:predict7}
\end{equation}
This relation is universal for the four angular-momentum tails first
entering at 6PN. It holds separately for $LI_3I_3$, $LJ_2J_2$,
$LI_2J_3$ and $LI_3J_2$, with all $C_m$ taken from the same sector.

The polynomials in Table~\ref{tab:sixpred} can also be determined from
the retarded 4PM, 5PM and 6PM half-angle coefficients for each sector
in Table~III of Ref.~\cite{Brunello:2026mkv}.
All three coefficients are then inputs, and Eq.~\eqref{eq:predict7}
gives the first prediction at 7PM. To convert the total half-angles in
Table~\ref{tab:sixcheck} to $C_m$, we use the leading-order relations
$j^{-1}=\vinf x$, $p_\infty=\vinf$ and $\Gamma_{\rm cm}=1$. Thus each
entry must be doubled and the factor of $\pi$ restored at even orders.
For example, the current quadrupole gives
$(C_4,C_5,C_6)=(15\pi/64,512/75,1421\pi/144)$. With
$Q_m\equiv Q(m)=C_m/K_{6,m}$, this gives
$(Q_4,Q_5,Q_6)=(6,112/15,406/45)$, in agreement with the orbital integral.

\begin{table}[htbp]
 \caption{\label{tab:sixpred}Polynomials and predicted full-angle
 coefficients for the leading 6PN sectors in Eq.~\eqref{eq:sectorNorm}.
 The 12PM column is the last nonzero even coefficient for each pair.}
 \centering\small
 \begin{ruledtabular}
 \begin{tabular}{lccc}
 Pair & $Q(m)$ & $C_7$ & $C_{12}$\\ \hline
 $LI_3I_3$ & $(6151m^2+6078m+8195)/1050$ & $1502464/525$ & $790075\pi/256$\\
 $LJ_2J_2$ & $2(m+1)(m+23)/45$ & $4096/45$ & $13013\pi/192$\\
 $LI_2J_3$ & $-4(80m^2+347m+311)/315$ & $-75776/105$ & $-65351\pi/96$\\
 $LI_3J_2$ & $4(-m^2+162m+475)/1575$ & $53248/1575$ & $1859\pi/96$
 \end{tabular}
 \end{ruledtabular}
\end{table}

\section{Conclusions}
\label{sec:conclusions}

The monopole and current-dipole differences in the in-in action couple
to the generators of time translations and rotations, respectively.
Their contributions to the mechanical balance laws of a nonspinning
binary reduce to Schott terms at 5PN. The asymptotic trajectories retain
the integrated time translation or rotation even when the endpoint
values of the Schott terms vanish. For the mass tail, the IR-divergent residue of
the resulting coordinate-time delay is fixed by the leading energy
radiated during the encounter. The Weinberg phase cancels from the
radiated energy and survives to first order in $E_-$ in the in-in action.

For all four families of angular-momentum tails, the same orbital integral
determines the dissipative rotation and the conservative action. This fixes
the dissipative contribution to the scattering angle in terms of the
conservative one at each PM order. At leading PN order for each multipole
pair, evaluating the integral on the Keplerian hyperbola also relates
different PM orders. A finite set of low-order coefficients then determines
the entire PM sequence for that pair.
The even sequence terminates, while the odd sequence continues to all orders.

\begin{acknowledgments}
I acknowledges support from the SwissMAP National Centre of Competence in Research.
I would like to thank Gabriel Almeida for useful discussions.
AI tools were used to assist with the calculations and with drafting this manuscript. The author independently verified all scientific results and takes full responsibility for the results discussed in this work.
\end{acknowledgments}

\appendix
\section{Rotation on the Newtonian hyperbola}
\label{app:orbit}

\subsection{Mass and current multipole contractions}

We derive the mass-quadrupole rotation integral in Eq.~\eqref{eq:J}
on the Newtonian hyperbola, then extend the calculation to the mass,
current and mixed multipole pairs in Eq.~\eqref{eq:Bfamilies}.
Let $h=L/\mu=b\vinf$ and decompose the velocity as
$\bm v=v_r\bm n+v_t\bm\lambda$, where $\bm n=\bm r/r$ and
$\bm\lambda=\hat{\bm L}\times\bm n$. Conservation of energy and angular
momentum gives
\begin{equation}
 \dot\phi=h/r^2,\qquad v_t=\vinf W,\qquad
 v_r^2=\vinf^2(1+2xW-W^2),\qquad
 \frac{\dd W}{\dd\phi}=-v_r/\vinf .
\end{equation}
It follows that $\dd^2W/\dd\phi^2=x-W$. The positive turning point
at pericenter fixes $W(0)=x+\sqrt{1+x^2}$ and the roots of $W$ give the
endpoints $\pm\phi_\infty$.

The Newtonian mass quadrupole is $I_{ij}=\mu r_{\langle i}r_{j\rangle}$,
where angular brackets indicate the symmetric trace-free projection.
Successive differentiation with $\aN=-GM\bm n/r^2$ gives
\begin{equation}
 A_{ij}\equiv I_{ij}^{(3)}
 =\frac{2GM\mu}{r^2}
       \big(3v_r n_{\langle i}n_{j\rangle}-4n_{\langle i}v_{j\rangle}\big).
\end{equation}
Only $D=A_{nn}-A_{\lambda\lambda}=-2GM\mu v_r/r^2$ and
$B=A_{n\lambda}=-4GM\mu v_t/r^2$ are needed. The basis rotates
with $\dot{\bm n}=\dot\phi\,\bm\lambda$ and
$\dot{\bm\lambda}=-\dot\phi\,\bm n$. Consequently the projections of the
fourth derivative are $I_{n\lambda}^{(4)}=\dot B+\dot\phi D$ and
$I_{nn}^{(4)}-I_{\lambda\lambda}^{(4)}=\dot D-4\dot\phi B$. The contraction
entering Eq.~\eqref{eq:omega} becomes
\begin{equation}
 \hat L^i\epsilon^{ikl}A_{kj}\dot A_{lj}
 =D\dot B-B\dot D+\dot\phi(D^2+4B^2) .
\end{equation}
Using $\dot v_r=v_t^2/r-GM/r^2$ and $\dot v_t=-v_r v_t/r$ gives
\begin{equation}
 \Omega=\frac{4G^2\mu^2(GM)^2}{15r^4}\dot\phi
             \left(14v_t^2-v_r^2+\frac{2GM}{r}\right).
\end{equation}
Energy conservation reduces the last bracket to $\vinf^2(15W^2-1)$.
Changing variables from $t$ to $\phi$ in $\Theta$ gives
Eq.~\eqref{eq:J}.

For the other multipole pairs, we evaluate the time derivatives of the
Newtonian multipole moments in Eq.~\eqref{eq:Bfamilies} using
$\ddot{\bm r}=-GM\bm r/r^3$ and project $\bm B$ onto
$\hat{\bm L}$. We then use the energy relation
for $v_r^2$ and $\dd t=r^2\dd\phi/h$. With the normalization
$\Theta=P_n F(x)$ of Eq.~\eqref{eq:sectorNorm}, the result at leading PN
order $n$ is
\begin{equation}
 F(x)=\int_{-\phi_\infty}^{\phi_\infty}\dd\phi\,
         W^4\mathcal P(1+2xW-W^2,W^2,xW),
 \label{eq:weighted}
\end{equation}
where $\mathcal P$ is a homogeneous polynomial of degree $D=n-4$ in
$v_r^2/\vinf^2$, $v_t^2/\vinf^2$ and $GM/(r\vinf^2)$. For the current
quadrupole this gives $F=2(4J_6+7J_8)/135$ after reduction with
Eq.~\eqref{eq:Jp}. The resulting PM polynomials $Q(m)$ for all four pairs
first entering at 6PN are given in Table~\ref{tab:sixpred}.

\subsection{Orbital integrals}

We first reduce the rotation integral for an arbitrary pair to a finite
sum of $J_p$ with even $p$, then derive the PM expansion of each integral.
Consider the integral
\[
 \int_{-\phi_\infty}^{\phi_\infty}\dd\phi\,
 \frac{\dd}{\dd\phi}\left(W^{p-1}\frac{\dd W}{\dd\phi}\right)
 =\left[W^{p-1}\frac{\dd W}{\dd\phi}\right]_{-\phi_\infty}^{\phi_\infty}.
\]
It vanishes for $p\ge2$ because $W=b/r$ tends to zero at both asymptotes
while $\dd W/\dd\phi=-v_r/\vinf$ remains finite. Expanding the derivative
and using $(\dd W/\dd\phi)^2=1+2xW-W^2$ and $\dd^2W/\dd\phi^2=x-W$
gives the recurrence
\begin{equation}
 pJ_p=(2p-1)xJ_{p-1}+(p-1)J_{p-2},\qquad
 J_0=2\phi_\infty,\qquad J_1=2+xJ_0 . \label{eq:Jp}
\end{equation}
Expanding Eq.~\eqref{eq:weighted} gives only terms
$x^j J_{4+2i+j}$ with $i,j\ge0$ and $i+j\le D$. In each such term,
use $xJ_q=[(q+1)J_{q+1}-qJ_{q-1}]/(2q+1)$ from Eq.~\eqref{eq:Jp}
to remove one power of $x$ at a time. After $j$ steps the remaining
indices are even and range from $4+2i$ to $4+2i+2j$. This proves
Eq.~\eqref{eq:finiteBasis} and determines its coefficients $b_s$ from
the multipole contraction.

For the mass-quadrupole tail, Eq.~\eqref{eq:J} gives
$F(x)=\Theta/P=2J_6-\tfrac{2}{15}J_4$. Starting from $J_0=2\phi_\infty$
and $J_1=2+xJ_0$, we apply the recurrence~\eqref{eq:Jp} successively
up to $p=6$. Substituting $J_4$ and $J_6$ in $F$ gives
\begin{align}
 F(x)={}&\phi_\infty\left(\frac{23}{20}+\frac{101}{4}x^2
                  +\frac{931}{12}x^4+\frac{231}{4}x^6\right)
 \nonumber\\
 &+x\left(\frac{1969}{180}+\frac{175}{3}x^2+\frac{231}{4}x^4\right).
 \label{eq:closed}
\end{align}
Since $\phi_\infty=\pi/2+\arctan x$, the even powers of $x$ come entirely
from the constant $\pi/2$ and terminate at $x^6$. The operation
$\delta\chi_{\FT}^{\tot}/P=5F+xF'$ preserves each power of $x$.
Restoring the factor $P\propto x^4$, we therefore find that the last
even contribution to the mass-quadrupole angle is at 10PM.

For fixed $p$, the recurrence for the Taylor coefficients $a_{p,k}$ follows
by differentiating the integral defining $J_p(x)$ in Eq.~\eqref{eq:Jp-def}
with respect to $x$. Both limits $\pm\phi_\infty(x)$ depend on $x$, so
\[
 J_p'(x)=\phi_\infty'(x)\bigl[W^p(\phi_\infty,x)+W^p(-\phi_\infty,x)\bigr]
 +p\int_{-\phi_\infty}^{\phi_\infty}\dd\phi\,W^{p-1}\partial_x W .
\]
The two contributions from the limits vanish for $p\ge1$ because
$W(\pm\phi_\infty,x)=0$. At fixed $\phi$, $\partial_xW=(1+xW)/(1+x^2)$,
so the remaining integral gives
$(1+x^2)J_p'=p(J_{p-1}+xJ_p)$. Eliminating $J_{p-2}$ with
Eq.~\eqref{eq:Jp} gives $J_{p-1}'=pJ_p-xJ_p'$ for $p\ge2$. Differentiating
the identity for $J_p'$ and equating powers of $x$ gives
\begin{equation}
 (1+x^2)J_p''+2xJ_p'=p(p+1)J_p,\qquad
 a_{p,k+2}=\frac{(p-k)(p+k+1)}{(k+1)(k+2)}a_{p,k}. \label{eq:ak}
\end{equation}
For arbitrary $p\ge2$, the two initial values are
$a_{p,0}=\sqrt{\pi}\,\Gamma((p+1)/2)/\Gamma(1+p/2)$ and
$a_{p,1}=p\,a_{p-1,0}$. Iterating Eq.~\eqref{eq:ak} gives both
parities in closed form,
\begin{equation}
 a_{p,k}=\frac{2^k\sqrt{\pi}\,\Gamma((p+k+1)/2)}
                {\Gamma(k+1)\Gamma(1+(p-k)/2)},\qquad
 (p+k-1)a_{p-2,k}=(p-k)a_{p,k}. \label{eq:orbital-coefficients}
\end{equation}
Substituting $p=4+2s$ and $k=m-4$ into $(m+1)a_{p,k}$ gives a
numerator proportional to $(m+1)\Gamma((m+1)/2+s)$ and a denominator
proportional to $\Gamma(5+s-m/2)$. Shifting these gamma functions to
common arguments and extracting $K_{n,m}$ gives the polynomial in
Eq.~\eqref{eq:kernel},
\begin{equation}
 Q(m)=\sum_{s=0}^{D}b_s
       \prod_{h=0}^{s-1}(m+1+2h)
       \prod_{h=s}^{D-1}(10+2h-m).
 \label{eq:Qconstruction}
\end{equation}
Each summand has $D$ factors, with empty products equal to one. As a
separate check, Eq.~\eqref{eq:Jp} expresses $J_{2k}$ as $J_0$ times a
polynomial in $x^2$ of degree at most $k$, plus an odd polynomial.
Only the constant $\pi$ in $J_0$ contributes to even powers. The largest
integral in Eq.~\eqref{eq:finiteBasis} is $J_{2n-4}$, which gives the
same upper bound $2n$ after restoring the four powers of $x$ in $P_n$.

\section{Extraction of the angle from the impulse}
\label{app:impulse}

The published impulse provides an independent check of the 6PM
mass-quadrupole scattering angle predicted by Eq.~\eqref{eq:rec}.
Let $\hat{\bm v}$ point along the incoming velocity and $\hat{\bm b}$
along the impact parameter. With deflection positive toward $-\hat{\bm b}$
and the outgoing speed fixed, the momentum is
$\bm p_{\rm out}=\mu\vinf(\hat{\bm v}\cos\chi-\hat{\bm b}\sin\chi)$.
At first order in the quadrupole failed tail, its contribution to the
impulse is therefore
\begin{equation}
 \delta\bm p_{\FT}=-\mu\vinf\,\delta\chi_{\FT}^{\tot}
        (\hat{\bm b}\cos\chi_{\rm N}+\hat{\bm v}\sin\chi_{\rm N}),\qquad
 \chi_{\rm N}=2\phi_\infty-\pi=2\arctan x .
\end{equation}
In particular $\cos\chi_{\rm N}=1-2x^2+O(x^4)$ and
$\sin\chi_{\rm N}=2x+O(x^3)$. The projections in Eqs.~(3.10)--(3.12)
of Ref.~\cite{Porto:2026fsd} give
\begin{align}
 -\frac{\hat{\bm b}\cdot\delta\bm p_{\FT}}{\mu\vinf P}
 &= C_4+C_5 x+(C_6-2C_4)x^2+O(x^3)
  =\frac{23\pi}{8}+\frac{1088}{15}x+\frac{661\pi}{8}x^2+O(x^3),\\
 -\frac{\hat{\bm v}\cdot\delta\bm p_{\FT}}{\mu\vinf P}
 &=2C_4 x+2C_5 x^2+O(x^3)
  =\frac{23\pi}{4}x+\frac{2176}{15}x^2+O(x^3).
\end{align}
The longitudinal impulse checks the 4PM and 5PM angle coefficients.
In the transverse projection the Newtonian deflection multiplies the
4PM rotation and contributes at 6PM. Restoring this term gives
$C_6=661\pi/8+2C_4=707\pi/8$, as in Table~\ref{tab:pm}.

\raggedright
\bibliography{local-dissipative-tails}
\end{document}